# Localizing Post-Quantum TLS Authentication Overhead in TLS 1.3: An Empirical Study for Migration Readiness

Md Tareq Hasan
*Institute of Information Technology*
*Jahangirnagar University*
Savar, Dhaka 1342, Bangladesh
tareqhasan926ice@gmail.com

Asif Alif
*University of Wyoming*
Laramie, WY 82071, USA
asifalif97@gmail.com

Khondokar Fida Hasan*
*School of Professional Studies*
*University of New South Wales (UNSW)*
Canberra, ACT 2601, Australia
fida.hasan@unsw.edu.au

***Abstract*—Over the past few years, post-quantum cryptography has moved from a research agenda into a standardization reality, and the discussion has shifted from whether migration is necessary to how deployed systems will absorb it. Because the replacement signatures are larger by orders of magnitude, migrating TLS authentication is widely assumed to be expensive. But where does that expense actually fall, on cryptographic computation, on baseline network latency, or on carrying the enlarged material across a constrained link? To answer this, this paper presents a measurement study spanning seven signature schemes across a 557-fold single-signature size range, from 64 B for ECDSA P-256 to 35,664 B for SLH-DSA-192f, over 802.11ac Wi-Fi and Classic Bluetooth BR/EDR, with 30 repetitions per configuration and per-handshake packet capture. Client and server CPU stay within 10 ms per handshake except for SLH-DSA-192f (48 ms); over Bluetooth, handshake duration rises from 0.12 s to 1.25 s and the non-client-CPU residual grows from 71% to 95% of the total. Baseline round-trip time cannot account for this, being a fixed property of a path. Instead, the time spent waiting inside the handshake grows by 7.65 ms per kilobyte carried ($R^2 = 0.999$ over all 48 signature–KEM pairings, SLH-DSA-192f included), matching the link's measured 0.75 Mb/s capacity rather than its 2.1 Mb/s nominal rate: the path is limited by serializing the enlarged material. On this testbed, a device can therefore pass a CPU-only readiness benchmark while substantial overhead still appears on its constrained path.**

## I. Introduction

The standardization landscape for post-quantum cryptography has matured substantially. NIST finalized its first three post-quantum standards on 13 August 2024 - ML-KEM for key encapsulation [1], ML-DSA as the primary signature scheme [2], and SLH-DSA as a conservative hash-based alternative [3] with a fourth signature standard, FN-DSA, under development as FIPS 206 [4] and HQC selected in March 2025 as a backup key encapsulation mechanism [5].

The question of how to move an already-deployed system onto these algorithms remains open. Existing systems were not designed around post-quantum parameters: their protocols, buffers, and link budgets were sized for classical material measuring in tens or low hundreds of bytes. Governments are meanwhile formalizing transition timelines [6]–[9], with the June 2026 OMB memorandum sequencing signature migration after key establishment: key establishment is prioritized through 2030 and digital signatures from 2031 [7], leaving authentication the part of the transition whose deployment characteristics are least settled. A body of guidance addresses this gap at the level of process: inventory, classify, prioritize, remediate [10], [11], with standards bodies adding discovery and interoperability testing [12] and crypto-agility guidance emphasizing coordinated changes across protocols, software and hardware [13]. This work establishes convincingly *that* migration is difficult. It does not establish *where*, within a concrete migration, that difficulty concentrates. Some obstacles a measurement study cannot resolve: incomplete inventories, vendor-controlled components, and national guidance that has not converged [13], [14]. We set those aside.

Nor is the difficulty uniform. Key establishment, authentication, and code signing differ in who must coordinate the change, whether the primitive can be negotiated at run time, and whether failure can be reversed (Table I), so where the cost falls in one need not predict the others. Localization must therefore be attempted one function at a time. This paper experimentally examines authentication, where post-quantum signatures substantially enlarge the objects carried during connection establishment: across the schemes evaluated here, authentication size ranges from 64 B for ECDSA P-256 to 35,664 B for SLH-DSA-192f, a 557-fold increase whose cost is not obvious a priori. The three functions are not compared experimentally here.

This leads to the question: *when TLS authentication objects increase in size under post-quantum migration, where does the resulting handshake overhead appear on a constrained communication path: in client computation, in baseline network latency, or in the cost, not accounted for by measured client CPU, associated with carrying the enlarged authentication material?* We answer it by holding the TLS stack and both endpoints fixed and varying the signature scheme and the transport.

The rest of the paper is structured as follows: Section II positions authentication within the broader migration problem,

*Corresponding author: Khondokar Fida Hasan (e-mail: fida.hasan@unsw.edu.au).

TABLE I
POSITIONING TLS AUTHENTICATION WITHIN PQC MIGRATION

| Property | Key Establishment | Authentication / PKI - Scope of This Study | Code Signing / Root of Trust |
| --- | --- | --- | --- |
| Primitive transition | ECDH → ML-KEM | ECDSA/RSA → PQ signatures | ECDSA/RSA → PQ firmware signatures |
| Migration boundary | Two communicating endpoints | CA/PKI ecosystem + endpoint | Hardware / OEM / supply chain |
| Negotiability / reversibility | Session-negotiated; reversible | Limited negotiation; partially reversible | Generally fixed; often irreversible |
| Primary deployment pressure | Endpoint interoperability | Large authentication objects and ecosystem coordination | Hardware trust-anchor replacement |

*This scoping synthesis is based on migration and crypto-agility guidance in [10], [13], [14]; the table is used only to motivate the selection of TLS authentication and was not itself established experimentally.*

Section III tests the three candidate explanations, Section IV draws the migration consequence, and Section V closes.

## II. FROM PQC MIGRATION TO TLS AUTHENTICATION

A key encapsulation mechanism establishes a shared secret so subsequent traffic remains confidential; a signature scheme establishes that a message originated from a claimed party and was not altered [1], [2]. ML-KEM serves key establishment; ML-DSA and SLH-DSA serve authentication, and this study concerns the latter. As Table I indicates, authentication presents broader coordination constraints than session-negotiated key establishment, because certificate credentials and trust chains are provisioned ahead of the connection and depend on issuers and relying parties [10]. Treating *signature size* as the variable to instrument follows directly, since the replacement signatures are not incrementally larger than those they replace. Table II lists the seven schemes of Section III.

### A. Prior Measurement Work

That post-quantum TLS cost is dominated by authentication size rather than computation is established. Sikeridis *et al.* evaluated NIST candidates in TLS 1.3 [15] over wide-area paths and found certificate-chain and CertificateVerify size drove handshake latency, with only compact lattice schemes competitive with RSA-3072 [16]. Paquin, Stebila, and Tamvada found under emulated conditions that latency masks the impact of computationally slow algorithms, while schemes fragmenting across many packets degrade sharply once loss exceeds a few percent [17]. Kampanakis and Kallitsis made the case that suppressing intermediate CA certificates (purely a byte-count reduction) speeds up handshakes [18]; certificate compression [19], KEMTLS, which replaces handshake signatures with KEMs [20], and Merkle Tree Certificates [21] likewise aim to reduce authentication bytes. Our contribution is therefore not that size matters, but *where*, on a constrained short-range link, that cost materializes and whether it behaves as a byte-proportional cost would. That work measures Internet-like TCP paths with MTUs in the low thousands of bytes; Classic Bluetooth BR/EDR [22], carried here over an RFCOMM/SLIP tunnel [23], fragments far more finely and offers well under 1 Mb/s of usable capacity. Constrained IoT deployments may instead use DTLS 1.3 [24] or OSCORE over CoAP [25]; this study measures TLS 1.3 over TCP.

TABLE II
NOMINAL SIGNATURE SIZE RELATIVE TO ECDSA P-256 AND MEASURED SERVER AUTHENTICATION BYTES

| Signature scheme | Nominal size (B) | × ECDSA | Cert. + CV (B) |
| --- | --- | --- | --- |
| ECDSA P-256 | 64 | 1.0× | 850 |
| RSA-2048 | 256 | 4.0× | 1,826 |
| Falcon-512 | 666 | 10.4× | 4,243 |
| ML-DSA-44 | 2,420 | 37.8× | 10,390 |
| ML-DSA-65 | 3,309 | 51.7× | 14,337 |
| ML-DSA-87 | 4,627 | 72.3× | 19,571 |
| SLH-DSA-192f | 35,664 | 557.3× | 107,567 |

Cert. + CV: server Certificate (leaf + CA: two signatures, two public keys) and CertificateVerify messages (`s_client -trace`, ML-KEM-512).

### B. Why Size of This Magnitude May Matter

The literature offers a specification-level reason to suspect that size of this magnitude matters. Early connection establishment bounds how much data can be sent before further acknowledgment or validation: the TCP initial congestion window is ten segments, roughly 14.6 kB at a typical maximum segment size [26], while QUIC restricts an unvalidated server to three times the data received from the client, roughly 3.6 kB given the standard 1,200-byte minimum Initial datagram [27], the two budgets plotted in Figure 1. The QUIC figure is a floor rather than a hard ceiling: the limit counts total bytes received and lifts once the client's address is validated. In our chains, the server's Certificate and CertificateVerify reach 10,390 B with ML-DSA-44, nearly three times the QUIC budget, and ML-DSA-87's 19,571 B exceeds the TCP window as well (Table II); in wide-area TLS 1.3 measurements, chains that outgrew the initial window added round trips, nearly doubling the handshake for Dilithium IV [16]. This establishes that a size-related cost is plausible, not that it dominates. Section III tests it by measurement.

## III. EXPERIMENT: TESTING THREE HYPOTHESES

### A. Testbed and Measurement Protocol

Table III summarizes the testbed. The client stood in for a Linux-capable edge node, the server for a gateway or backend; both ran OpenSSL with the Open Quantum Safe provider and its liboqs library [28], compiled from source. Post-quantum algorithms were applied only at the TLS layer; wireless association and Bluetooth pairing were unchanged.

Two quantities define the residual. Wall-clock duration $T_{\text{wall}}$ is the end-to-end cost an application experiences; Client CPU time $T_{\text{cpu}}$, computed as user plus system time, isolates what the client spent on computation. The difference,

$$T_{\text{residual}} = T_{\text{wall}} - T_{\text{cpu}}, \tag{1}$$

captures wall-clock time not accounted for by measured client CPU. It may include communication and protocol-stack effects, waiting, scheduling, and server-side processing; it is therefore not a direct measurement of transmission time. To decompose it, we also recorded per handshake the client's CPU and wall time inside the handshake, $T_{\text{cpu,hs}}$ and $T_{\text{hs}}$ (library interposer), the server's CPU time $T_{\mathrm{srv}}$, and a server-side packet capture (packets, bytes, retransmissions, per-packet timing). The time in which neither endpoint computes,

$$T_{\mathrm{wait}} = T_{\mathrm{hs}} - T_{\mathrm{cpu,hs}} - T_{\mathrm{srv}}, \tag{2}$$

is spent waiting for the link; it is a lower bound, since computation can overlap transmission. Signing and verification were also timed in isolation, and the idle-link round-trip time separately.

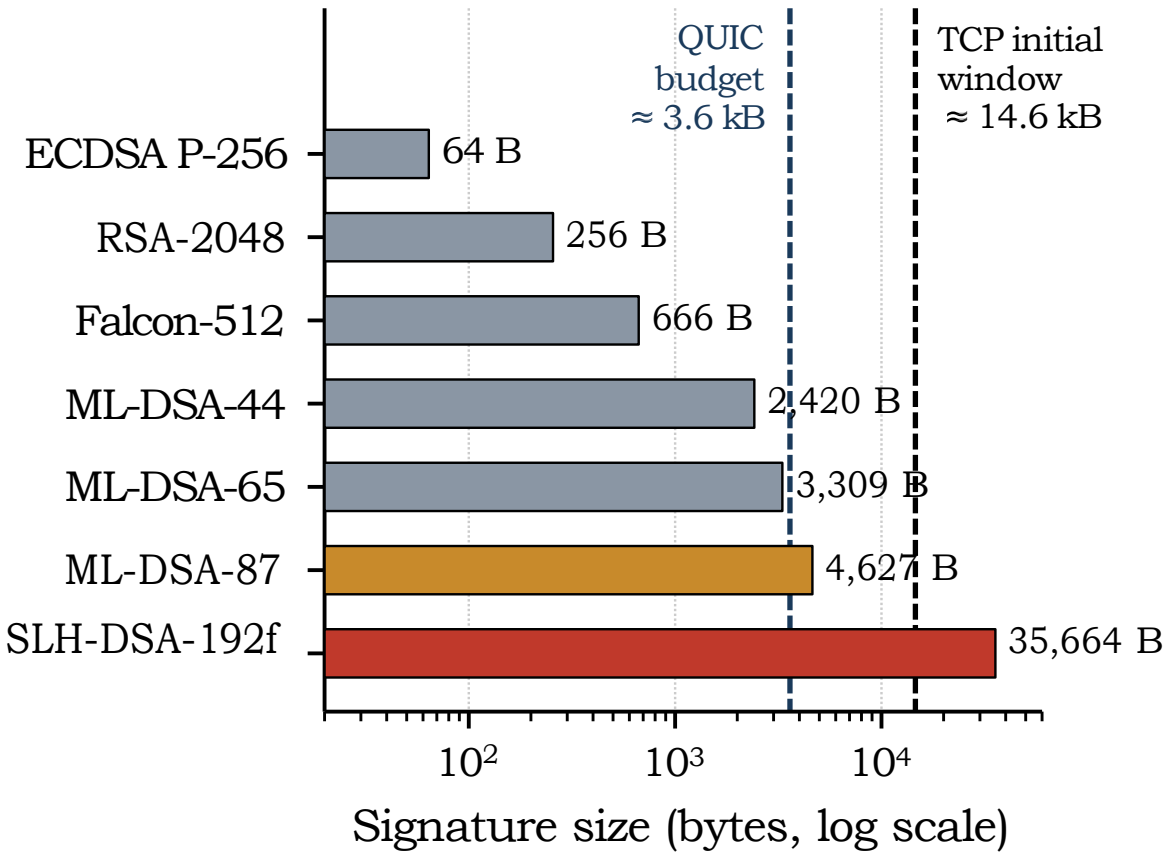

Fig. 1. Signature sizes evaluated in this study relative to representative early-connection transport budgets: the QUIC anti-amplification allowance (≈3.6 kB) and the TCP initial congestion window (≈14.6 kB) [26], [27]. Shading marks where each budget is first exceeded: ML-DSA-87 is the smallest scheme whose signature alone exceeds the QUIC allowance, and SLH-DSA-192f the only one exceeding the TCP initial window. Signature size alone understates the transport pressure, since the authentication flight carries the leaf and CA certificate signatures and the corresponding public keys.

Each of 48 signature–KEM pairings (the schemes of Table II and a composite ML-DSA-44+RSA-2048 certificate, with six KEMs) was measured 30 times per transport in randomized order after a discarded warm-up round; every handshake negotiated the requested KEM, as verified in the capture. We report means with 95% confidence intervals; per pairing, the median coefficient of variation is 2.6% on Bluetooth and 16% on Wi-Fi, and medians lie within 5 ms and 8 ms of the means. Results are the mean across three ML-KEM-based pairings in Table III (90 handshakes) for each signature scheme, reducing dependence on any single key-encapsulation choice; FrodoKEM, whose own much larger contribution to handshake size would confound that isolation, enters only the per-KEM analysis of Section III-D. Unlike the companion evaluation of post-quantum TLS over short-range wireless links [29], which compares algorithm combinations for overall PQC-TLS feasibility, the present analysis does not rank algorithms but localizes the source of overhead.

Three controls bound these measurements. First, every CA and server certificate was signed with the scheme under test, checked at each chain position; the server sends leaf and CA certificates and requests no client certificate. This check showed that the SLH-DSA-192f chain of the companion single-run measurements [29] carried ML-DSA-87 signatures, which explains their anomalous SLH-DSA-192f point; all chains were regenerated. Second, power saving (Wi-Fi power-save, Bluetooth sniff mode) was off, and every block was repeated with it on (Section III-C). Third, no control traffic crossed the measured link; Bluetooth was off during the Wi-Fi blocks, and the client's Wi-Fi, which shares its radio, during the Bluetooth blocks. Over Bluetooth, SLIP runs over RFCOMM with a 296-byte IP MTU (Table III); its nominal 115,200 baud does not limit RFCOMM, whose measured TCP capacity is 0.75 Mb/s (iperf3, 30 runs). The server was the piconet central throughout, since the role changes the idle round trip (21 against 9 ms) although handshake time changes by only 1.4 %.[1]

TABLE III
TESTBED AND MEASUREMENT CONFIGURATION

| Parameter | Value |
|---|---|
| Client | Raspberry Pi 4 Model B, Cortex-A72, 4 GB RAM, Debian 13 |
| Server | Ubuntu 22.04 laptop, AMD Ryzen 5 4500U, 8 GB RAM |
| TLS stack | OpenSSL 3.4.0, liboqs 0.13.0, oqs-provider 0.8.0, TLS 1.3 |
| Wi-Fi path | 802.11ac (5 GHz) via access point; power-save off |
| Bluetooth path | BR/EDR, RFCOMM/SLIP tunnel (point-to-point); sniff off |
| Bluetooth link | RFCOMM ch. 1; MTU 296 B (IP), 1,021 B (ACL); server central |
| Separation | 5 m, fixed |
| KEM pairings averaged | ML-KEM-512, ML-KEM-768, P-256+ML-KEM-512 hybrid |
| Repetitions | $n = 30$ per configuration (48 pairings per transport) |

This design gives three explicit, falsifiable predictions. If the overhead of post-quantum authentication is computational, client CPU time should rise with signature size. If it is a matter of baseline network latency, the Bluetooth penalty should track a fixed property of the path and not vary with the scheme carried over it. If it is associated with the constrained path, it should appear on that path and be traceable to the residual rather than to $T_{\mathrm{cpu}}$.

## *B. H1: Is the Overhead Computational?*

Table IV reports client CPU time alongside handshake duration for both transports, by signature size. Over the whole client process, CPU time spans 0.034 s to 0.037 s for the six schemes up to 4.6 kB and reaches 0.062 s for SLH-DSA-192f. Inside the handshake, client CPU is 6.0–8.5 ms for those six schemes and 31.8 ms for SLH-DSA-192f, and server CPU, which includes signing CertificateVerify, is 1.3–1.9 ms and 16.6 ms. Computation therefore does grow at the top of the range, but client and server together add at most 41 ms per handshake while the Bluetooth handshake grows by 1.13 s; across the six smaller schemes they add 2.4 ms against 0.20 s. The 557-fold growth in signature size therefore does not produce a corresponding growth in measured computation, and the observations are inconsistent with client computation as the dominant source.

Two observations bound this. The whole-process figure contains 28–30 ms of fixed client CPU outside the handshake (start-up, provider and certificate loading), which is why the handshake is also timed on its own. Inside it, the SLH-DSA-192f increase is cryptographic: timed in isolation, one SLH-

[1] Scripts, certificates, configuration, and results: https://drive.google.com/uc?id=1ldQc416495O1-ACj5X7NnoYZv1naAxrN

TABLE IV
TLS Handshake Time, CPU Time and Non-Client-CPU Residual, by Signature Scheme (Mean of ML-KEM Pairings, 90 Handshakes Each)

| Signature scheme | Size (B) | Server flight (B) | Client CPU (s) | Client CPU, hs (ms) | Server CPU, hs (ms) | Wi-Fi handshake (s) | BT handshake (s) | BT non-client-CPU share | BT wait, hs (s) |
|---|---|---|---|---|---|---|---|---|---|
| ECDSA P-256 | 64 | 2,042 | 0.035 | 6.3 | 1.3 | 0.071 ± 0.003 | 0.118 ± 0.003 | 70.7% | 0.041 |
| RSA-2048 | 256 | 3,017 | 0.034 | 6.0 | 1.9 | 0.072 ± 0.004 | 0.127 ± 0.002 | 73.0% | 0.050 |
| Falcon-512 | 666 | 5,434 | 0.034 | 6.2 | 1.6 | 0.070 ± 0.003 | 0.153 ± 0.002 | 77.4% | 0.076 |
| ML-DSA-44 | 2,420 | 11,581 | 0.035 | 6.9 | 1.4 | 0.072 ± 0.003 | 0.217 ± 0.002 | 83.7% | 0.141 |
| ML-DSA-65 | 3,309 | 15,528 | 0.036 | 7.5 | 1.5 | 0.083 ± 0.004 | 0.257 ± 0.002 | 85.9% | 0.181 |
| ML-DSA-87 | 4,627 | 20,762 | 0.037 | 8.5 | 1.6 | 0.085 ± 0.004 | 0.314 ± 0.002 | 88.1% | 0.236 |
| SLH-DSA-192f | 35,664 | 108,890 | 0.062 | 31.8 | 16.6 | 0.122 ± 0.004 | 1.251 ± 0.002 | 95.1% | 1.133 |

Means with 95% confidence intervals; power-save and sniff mode off. Client CPU (user + system, whole process), CPU inside the handshake (hs) and server flight (TCP payload of the server's first flight) are from the Bluetooth runs. Share: residual (1) over handshake time, from unrounded means; wait: (2).

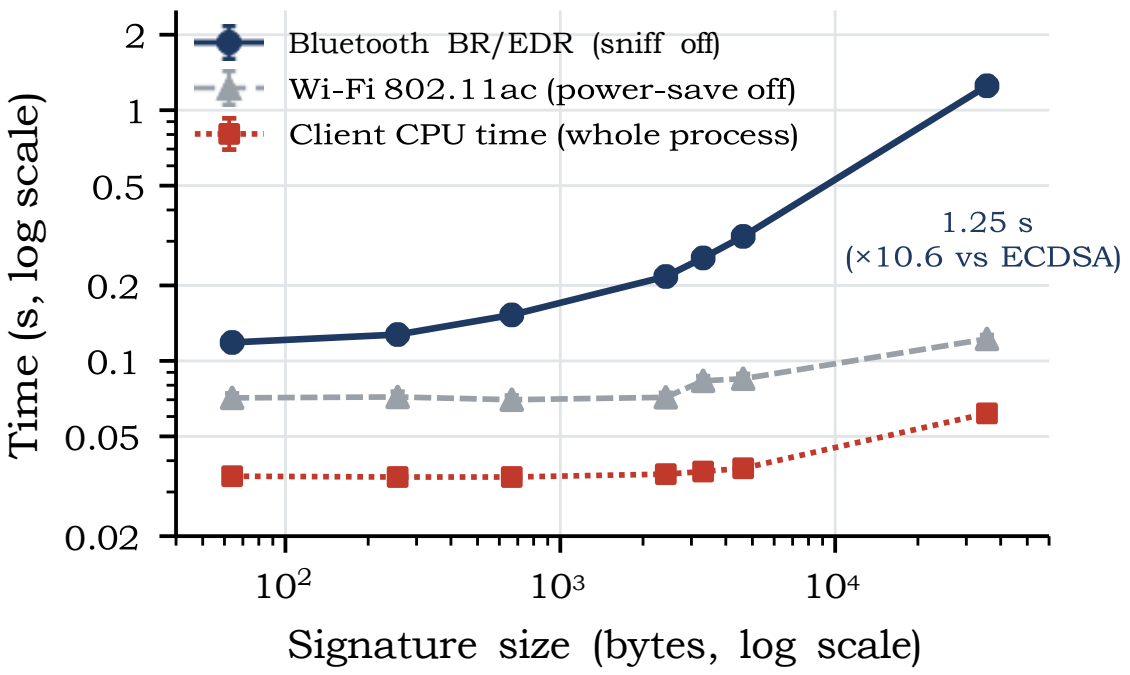

Fig. 2. Handshake duration versus signature size for both transports, with client CPU time for reference (ML-KEM pairings; 95% confidence intervals are smaller than the markers). Bluetooth rises 2.65× up to ML-DSA-87 and 10.6× to SLH-DSA-192f; Wi-Fi only where the server flight outgrows the TCP initial window.

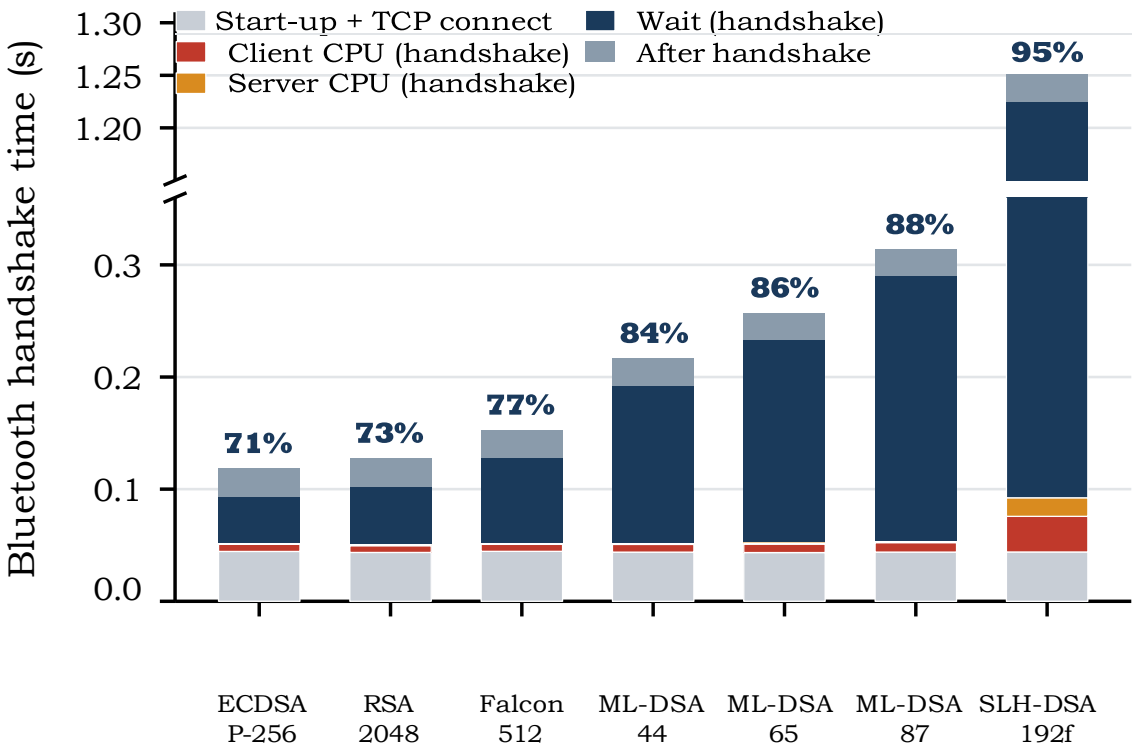

Fig. 3. Bluetooth handshake time decomposed (means of the ML-KEM pairings): start-up and TCP connect, client and server CPU inside the handshake, waiting time (2), and the part after the handshake. Labels give the non-client-CPU share (1). Only the waiting time grows with signature size, from 41 ms to 1.13 s.

DSA-192f verification takes 9.3 ms on the client, which performs two, and one signature 13.2 ms on the server, against at most 0.6 ms for every other scheme: server signing, measured directly, is small next to the Bluetooth growth.

### *C. H2: Is the Overhead Baseline Network Latency?*

A second explanation is that Bluetooth is simply the higher-latency transport and the penalty reflects that difference rather than anything specific to post-quantum authentication. Table V reports the idle-link round-trip time of each path.

TABLE V
Baseline Round-Trip Time by Transport

| Transport | PS off (ms) | PS on (ms) | Topology |
|---|---|---|---|
| Wi-Fi 802.11ac | 6.6 | 40.9 | Client–access point–server |
| Bluetooth BR/EDR | 21.0 | 21.0 (277*) | Direct point-to-point tunnel |

Medians of ≈28,800 idle-link ICMP probes; PS: power-save (Wi-Fi) or sniff mode (Bluetooth). *First probe after ≥1 s idle.

We do not reject this explanation by comparing the two baselines. With power saving off, Bluetooth is indeed the slower path (21.0 against 6.6 ms); with it on, the Wi-Fi idle round trip rises to 40.9 ms with a tail to the 100 ms beacon interval, the artifact behind the 100–130 ms of the companion measurements [29,31,32]. The rejection rests instead on a property independent of either figure's accuracy: a baseline round-trip time is a fixed characteristic of a path, identical for every signature scheme measured over it (the idle round trip does not differ between pairings, Kruskal–Wallis $p \geq 0.18$, and the TCP round trip inside the Bluetooth handshakes varies by under 0.3 ms), and a constant cannot produce a penalty that grows with signature size. On Bluetooth the residual rises from 0.084 s to 1.190 s over a fixed link whose RTT does not change between schemes, so whatever produces that growth is not the path's baseline latency.

Nor does the growth come from more round trips. In units of the idle round-trip time, the waiting time (2) grows from about two for ECDSA P-256 to fifty-four for SLH-DSA-192f, but the link's bandwidth–delay product ($0.75\,\text{Mb/s} \times 21\,\text{ms} \approx 2\,\text{kB}$) is below the TCP initial window (ten 256-byte segments), and the packet timestamps show the server's flight leaving at the link rate: what grows with size is the time to serialize the flight (Section III-D).

Power saving, finally, explains the variability of the companion Wi-Fi measurements. Wi-Fi power-save adds a median 28 ms per handshake (Hodges–Lehmann shift), in the TCP connect (+42 ms) while the access point buffers frames for the dozing client; it doubles the coefficient of variation (16% to 37%) and stalls 6 of 1,440 connects beyond 0.5 s. Bluetooth sniff mode adds 0.18 s, almost all before the handshake (the wait for the next sniff anchor), and changes neither the time inside the handshake (shift 1.1 ms, $p = 0.79$) nor its dependence on bytes. The companion single-run values fall inside our power-save-on ranges for 34/48 Wi-Fi and 40/48 Bluetooth pairings, but inside the power-save-off ranges for only 4 and 0.

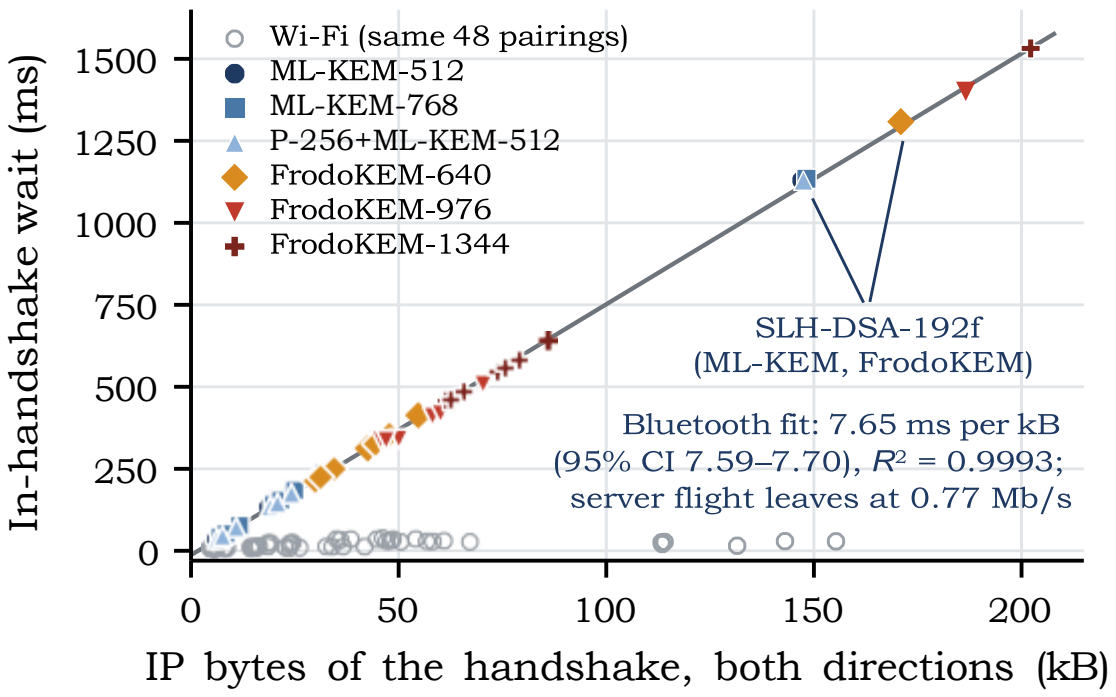

Fig. 4. Waiting time inside the handshake (2) versus IP bytes in both directions (medians of 30 runs, 48 signature–KEM pairings). On Bluetooth one line fits every signature and KEM, SLH-DSA-192f included, at the link's measured capacity; over Wi-Fi (hollow) the same handshakes wait 5–40 ms, set by round trips.

### *D. H3: Does the Size-Dependent Overhead Appear on the Constrained Path?*

Figure 2 plots all three quantities from Table IV against signature size on a logarithmic axis. With power-save off, the Wi-Fi curve stays within 0.070–0.085 s up to ML-DSA-87 and reaches 0.122 s for SLH-DSA-192f. Its cost grows in round-trip steps: flights up to about 13 kB fit the TCP initial window (ten 1,448-byte segments), ML-DSA-65 and ML-DSA-87 need one more window (about +11 ms) and SLH-DSA-192f three to four, so a linear fit of residual against signature size is weak ($r = 0.87$, 95% CI 0.20–0.99, six schemes). The Bluetooth curve rises monotonically from 0.118 s to 0.314 s up to ML-DSA-87 ($2.65\times$) and to 1.251 s for SLH-DSA-192f, every scheme above about 2 kB taking 3.0–$10.2\times$ its Wi-Fi time.

The decomposition localizes that growth. The residual (1) rises from 0.084 s to 1.190 s on Bluetooth and its share of total handshake time climbs from 70.7 % to 95.1 % monotonically across the seven schemes, whereas on Wi-Fi it stays at 55–61 %. Separating server CPU and in-handshake client CPU (Fig. 3) shows that the growing part is the waiting time (2), from 41 ms to 1.13 s, while start-up (44 ms) and the part after the handshake (24–26 ms) stay constant. The growth is therefore concentrated outside measured computation and appears on the constrained Bluetooth path.

*1) The residual is a byte-proportional cost:* Before drawing a transport conclusion we test the residual against the model such a conclusion implies: if it were dominated by the time to put additional bytes on the wire, it should grow in proportion to the bytes each handshake carries, at the link's usable rate, for every scheme. Fig. 4 shows that it does. Across all 48 signature–KEM pairings the waiting time (2) is one linear function of the IP bytes exchanged in both directions: 7.65 ms per kB (95% CI 7.59–7.70), $R^2 = 0.9993$ on pairing medians and 0.999 on all 1,440 handshakes, SLH-DSA-192f, the composite certificate and all six KEMs included; waiting is a median 92% of the in-handshake time. Packet timestamps show the server's flight leaving at 0.77 Mb/s, the measured TCP capacity (0.75 Mb/s), not the 2.1 Mb/s nominal rate. Per KEM, Bluetooth handshakes average 327–338 ms with ML-KEM and 524–800 ms with FrodoKEM, whose 10–22 kB key shares cross the link both ways; over Wi-Fi (81–84 and 91–182 ms) FrodoKEM costs mainly client CPU.

Over the six schemes up to 4.6 kB the residual again tracks signature size almost linearly ($r = 0.999$, 95% CI 0.990–1.000; 41.5 $\mu$s per byte plus 84 ms), as the companion data suggested ($r = 0.9996$). Six points cannot validate such a fit, and its slope is not a rate: each nominal signature byte puts about 4.0 bytes on the wire (three signatures and two public keys; Table II), so the slope corresponds to 0.78 Mb/s on the wire, the link capacity rather than a rate an order of magnitude below it. This accounting also resolves SLH-DSA-192f: it lies 374 ms below the six-scheme signature-size line only because its public keys are small (48 B against 1.3–2.6 kB for ML-DSA), and on the bytes-on-the-wire line of Fig. 4; its earlier position far below both came from ML-DSA-87 certificates. Fragmentation acts through capacity, not extra exchanges: each IP packet travels in its own ACL packet (median 112 per handshake from the server; no HCI fragmentation in 4,320 handshakes), framing adds 5.5% to the server's bytes, and 2 of 1,440 handshakes saw a TCP retransmission. On this link the overhead is thus not computation and not baseline RTT but serialization of the enlarged authentication and key-exchange material at the usable rate.

## IV. Discussion: Migration Implications

### *A. Answering the Research Question*

The overhead is not predominantly cryptographic computation, which on both endpoints together grew by at most 41 ms across a 557-fold size range while the Bluetooth handshake grew by 1.13 s. It is not predominantly baseline network latency, which is fixed for a given path and so cannot produce a scheme-dependent penalty. What remains, and what the residual decomposition localizes directly, is a cost concentrated outside client computation that appears specifically on the constrained path as authentication material grows.

With bytes on the wire measured, that cost is transport-bound in the strict sense. On Bluetooth the waiting time inside the handshake is linear in the bytes carried, at the link's usable capacity, for every signature and KEM; over Wi-Fi, whose capacity is two orders of magnitude higher, the same material costs round trips instead, as flights outgrow the TCP initial window, consistent with each path's bandwidth–delay product (about 2 kB on Bluetooth, 87 kB on Wi-Fi) relative to that window.

The consequence for migration practice is specific. A readiness assessment that benchmarks ML-DSA or SLH-DSA signing and verification on a target device, and finds the CPU cost acceptable, answers only part of the question: here post-quantum authentication added at most 41 ms of measured CPU, while the dominant penalty appeared on the constrained path, invisible to a benchmark that never leaves the endpoint. Three rates must be kept apart: the nominal rate (2.1 Mb/s for BR/EDR; a 325 Mb/s Wi-Fi PHY rate); the usable rate, which TLS goodput reaches for every pairing (0.757 Mb/s after the handshake against a 0.751 Mb/s TCP capacity on Bluetooth; 104.8 against 105.0 Mb/s on Wi-Fi); and the transmission cost of authentication data, about 11 ms per kilobyte at 0.75 Mb/s, i.e., 9 ms for ECDSA P-256, 0.11 s for ML-DSA-44 and 1.15 s for SLH-DSA-192f (Table II). Readiness is better modeled as compute capability, authentication object size, and the path’s usable capacity together, which argues for evaluating bytes transmitted per handshake against a deployment’s usable throughput and MTU, not merely cycles per signature, and for treating scheme selection as a transport-budget consideration wherever certificate chains and `CertificateVerify` payloads can be kept compact.

### *B. Limitations*

What we expect to carry over is the model rather than the rate: waiting time equals bytes on the wire over usable capacity, while the serialization rate itself belongs to this RFCOMM/SLIP link and will differ on other Bluetooth profiles. The waiting time (2) is a lower bound, since computation can overlap transmission, and whole-process times include 50–70 ms outside the handshake that the residual (1) attributes to it. The two paths also differ in topology as well as link technology (Table III), so “transport” bundles covarying factors rather than a single isolated variable, and the findings concern gateway-class hardware [29,30] rather than RFC 7228 Class 0–2 microcontrollers or Bluetooth Low Energy, Zigbee, or LoRaWAN devices.

## V. CONCLUSION

This paper investigates where size-dependent overhead in post-quantum TLS authentication appears on a constrained path. We measured seven signature schemes over 802.11ac Wi-Fi and Classic Bluetooth BR/EDR on off-the-shelf edge hardware, spanning a 557-fold single-signature size range, 30 times per configuration with per-handshake packet capture. Client and server CPU together grew by at most 41 ms while the Bluetooth handshake grew from 0.12 s to 1.25 s, the non-client-CPU residual growing from 70.7 % to 95.1 % of total handshake time. The growth is therefore concentrated outside computation, on the constrained path, where waiting time inside the handshake is proportional to the bytes carried (7.65 ms per kB, $R^2 = 0.999$ over all 48 pairings, SLH-DSA-192f included) at the link’s measured 0.75 Mb/s capacity rather than its 2.1 Mb/s nominal rate: a path limited by serialization rather than by round trips. The SLH-DSA-192f outlier of the single-run data was a certificate-chain error. The practical implication, on this testbed, is that endpoint CPU benchmarks alone are insufficient for post-quantum migration readiness: authentication object size must be evaluated against the path’s usable rate, which on a small-MTU tunnel may sit well below its nominal capacity.